\documentclass[12pt]{article}
\usepackage[english]{babel}

\usepackage{fullpage}
\usepackage{cite}

\usepackage{newpxtext,newpxmath}

\let\coloneqq\relax

\usepackage[utf8]{inputenc}
\usepackage{amsthm}
\usepackage{amssymb}
\usepackage{amsmath}
\usepackage{bbold}
\usepackage{bbm}
\usepackage[pdftex, backref=page]{hyperref}
\usepackage{braket}
\usepackage{dsfont}
\usepackage{mathdots}
\usepackage{mathtools}
\usepackage{enumerate}
\usepackage[shortlabels]{enumitem}
\usepackage{csquotes}
\usepackage{stmaryrd}
\usepackage[cal=boondox]{mathalfa}
\usepackage{graphicx}
\usepackage{stackengine}
\usepackage{scalerel}
\usepackage{tensor}       
\usepackage{array}
\usepackage{makecell}
\newcolumntype{x}[1]{>{\centering\arraybackslash}p{#1}}
\usepackage{tikz}
\usepackage{pgfplots}
\usetikzlibrary{shapes.geometric, shapes.misc, positioning, arrows, arrows.meta, decorations.pathreplacing, decorations.pathmorphing, patterns, angles, quotes, calc}
\usepackage{booktabs}
\usepackage{xfrac}
\usepackage{siunitx}
\usepackage{centernot}
\usepackage{comment}
\usepackage{chngcntr}
\usepackage{caption}
\usepackage{subcaption}

\newtheorem{thm}{Theorem}
\newtheorem*{thm*}{Theorem}
\newtheorem{prop}[thm]{Proposition}
\newtheorem*{prop*}{Proposition}
\newtheorem{lemma}[thm]{Lemma}
\newtheorem*{lemma*}{Lemma}

\newtheorem*{cor*}{Corollary}

\newtheorem*{cj*}{Conjecture}

\newtheorem*{Def*}{Definition}

\newtheorem*{question*}{Question}

\newtheorem*{problem*}{Problem}

\makeatletter
\def\thmhead@plain#1#2#3{%
  \thmname{#1}\thmnumber{\@ifnotempty{#1}{ }\@upn{#2}}%
  \thmnote{ {\the\thm@notefont#3}}}
\let\thmhead\thmhead@plain
\makeatother

\theoremstyle{definition}
\newtheorem{rem}[thm]{Remark}

\newcommand{\bb}{\begin{equation}\begin{aligned}\hspace{0pt}}
\newcommand{\bbb}{\begin{equation*}\begin{aligned}}
\newcommand{\ee}{\end{aligned}\end{equation}}
\newcommand{\eee}{\end{aligned}\end{equation*}}
\newcommand*{\coloneqq}{\mathrel{\vcenter{\baselineskip0.5ex \lineskiplimit0pt \hbox{\scriptsize.}\hbox{\scriptsize.}}} =}

\newcommand{\ketbra}[1]{\ket{#1}\!\!\bra{#1}}

\renewcommand{\epsilon}{\varepsilon}

\newcommand{\id}{\mathds{1}}

\DeclareMathOperator{\Tr}{Tr}

\DeclareMathAlphabet{\pazocal}{OMS}{zplm}{m}{n}

\DeclareMathOperator{\supp}{supp}

\newcommand{\lsmatrix}{\left(\begin{smallmatrix}}
\newcommand{\rsmatrix}{\end{smallmatrix}\right)}

\stackMath

\stackMath

\makeatletter
\newcommand*\rel@kern[1]{\kern#1\dimexpr\macc@kerna}
\newcommand*\widebar[1]{%
  \begingroup
  \def\mathaccent##1##2{%
    \rel@kern{0.8}%
    \overline{\rel@kern{-0.8}\macc@nucleus\rel@kern{0.2}}%
    \rel@kern{-0.2}%
  }%
  \macc@depth\@ne
  \let\math@bgroup\@empty \let\math@egroup\macc@set@skewchar
  \mathsurround\z@ \frozen@everymath{\mathgroup\macc@group\relax}%
  \macc@set@skewchar\relax
  \let\mathaccentV\macc@nested@a
  \macc@nested@a\relax111{#1}%
  \endgroup
}

\counterwithin*{equation}{part}
\counterwithin*{thm}{part}
\counterwithin*{figure}{part}

\tikzset{meter/.append style={draw, inner sep=10, rectangle, font=\vphantom{A}, minimum width=30, line width=.8, path picture={\draw[black] ([shift={(.1,.3)}]path picture bounding box.south west) to[bend left=50] ([shift={(-.1,.3)}]path picture bounding box.south east);\draw[black,-latex] ([shift={(0,.1)}]path picture bounding box.south) -- ([shift={(.3,-.1)}]path picture bounding box.north);}}}
\tikzset{roundnode/.append style={circle, draw=black, fill=gray!20, thick, minimum size=10mm}}
\tikzset{squarenode/.style={rectangle, draw=black, fill=none, thick, minimum size=10mm}}

\definecolor{Blues5seq1}{RGB}{239,243,255}
\definecolor{Blues5seq2}{RGB}{189,215,231}
\definecolor{Blues5seq3}{RGB}{107,174,214}
\definecolor{Blues5seq4}{RGB}{49,130,189}
\definecolor{Blues5seq5}{RGB}{8,81,156}

\definecolor{Greens5seq1}{RGB}{237,248,233}
\definecolor{Greens5seq2}{RGB}{186,228,179}
\definecolor{Greens5seq3}{RGB}{116,196,118}
\definecolor{Greens5seq4}{RGB}{49,163,84}
\definecolor{Greens5seq5}{RGB}{0,109,44}

\definecolor{Reds5seq1}{RGB}{254,229,217}
\definecolor{Reds5seq2}{RGB}{252,174,145}
\definecolor{Reds5seq3}{RGB}{251,106,74}
\definecolor{Reds5seq4}{RGB}{222,45,38}
\definecolor{Reds5seq5}{RGB}{165,15,21}

\allowdisplaybreaks

\usepackage[most,breakable]{tcolorbox}
	{\expandafter\ifstrequal\expandafter{#1}{orange}{\begin{tcolorbox}[colback=red!15,colframe=orange!15,breakable,enhanced]}{\begin{tcolorbox}[colback=Blues5seq1,colframe=Blues5seq5,breakable,enhanced]}}%
	{\end{tcolorbox}}

\usepackage{authblk}
\usepackage[dvipsnames]{xcolor}

\allowdisplaybreaks 
\usepackage{graphicx,import,xcolor,transparent} 
\usepackage{centernot}

\usepackage{caption} 
\usepackage{subcaption}
\usepackage{tabularray}
\UseTblrLibrary{booktabs} 
\usepackage{pifont}

\usepackage{titlesec}

\begin{document}

\title{\vspace{-1.5em}Frenkel's formula without complex analysis}

\author[1]{\normalsize Filippo Girardi\thanks{filippo.girardi@sns.it}}
\affil[1]{Scuola Normale Superiore, Piazza dei Cavalieri 7, 56126 Pisa, Italy}
\setcounter{Maxaffil}{0}
\renewcommand\Affilfont{\itshape\small}
\date{}
\maketitle
\vspace{-1.5em}
\begin{abstract}
In this note, we provide an elementary proof of Frenkel's formula for the Umegaki relative entropy and investigate analogous integral representations for the Belavkin--Staszewski relative entropy.
\end{abstract}
\titleformat*{\section}{\large\bfseries}
\titleformat*{\subsection}{\normalsize\bfseries}

\section{Introduction}
Let $A\geq 0$ and $B>0$ be operators on a finite-dimensional Hilbert space $\mathcal{H}$, and denote by $E_\gamma(A\|B)\coloneqq \Tr(A-\gamma B)_+$ the so-called \emph{hockey-stick divergence}, where $X_+$ is the positive part of $X$. We use the standard convention $0\log 0 =0$.
The integral representation of the Umegaki relative entropy provided by Frenkel \cite{Frenkel2023} in terms of the hockey-stick divergences can be written as
\bb\label{eq:Frenkel}
\Tr[A(\log A-\log B)]
=\Tr[A-B]+\int_1^\infty\frac{dt}t\,E_t(A\|B)+\int_1^\infty\frac{dt}{t^2}\,E_t(B\|A).
\ee
This expression provides a remarkably simple proof of the data-processing inequality for the Umegaki relative entropy, since the latter immediately inherits this property from the hockey-stick divergences.
The integral representation \eqref{eq:Frenkel} has proved to be a powerful tool for establishing stronger continuity bounds on quantum entropies \cite{Berta_2025} and a source of inspiration for defining a new class of quantum $f$-divergences \cite{Hirche_2024}. It was subsequently shown to be equivalent to the recently introduced \emph{operator layer-cake representation} \cite{cheng2025operatorlayercaketheorem, cheng2026errorexponentsquantumpacking, liu2025layercakerepresentationsquantum}. Originally, in the classical setting, the analogue of \eqref{eq:Frenkel} for arbitrary \(f\)-divergences was established by Sason and Verd\'u\cite{Sason_2016}; in that setting, the proof is essentially an elementary application of Taylor's formula with integral remainder (see, e.g., \cite[App.\ A]{Hirche_2024}). The original proof provided by Frenkel and the equivalent operator layer-cake representations rely heavily on complex analysis and do not carry over the striking simplicity and beauty of the classical proof to the quantum setting. The approach in the general setting of \cite{schmitt2026relativeentropyrepresentationstracial} does not fully address this issue either. A natural question \cite{Les_Diablerets} is whether a more elegant and elementary proof of Frenkel's formula can be found, possibly without complex analysis. 	In this note, we answer this question in the affirmative.
In addition, we extend our investigations to the Belavkin--Staszewski relative entropy, studying whether a representation analogous to Frenkel’s formula -- namely, an integral of quantities that satisfy the data-processing inequality, e.g.\ some variant of the hockey-stick divergences -- can be obtained or not.
\newpage
\section{An elementary proof of Frenkel's formula}\label{sec:elementary}

 Let $H$ be a Hermitian matrix and let $n_+(H)$ be the number of strictly positive eigenvalues of $H$, with multiplicity.
\begin{lemma} For all $A\geq0$ and $C>0$,
\bb\label{eq:count}
\int_0^\infty n_+\big(\tfrac At-C\big)\,dt
=\int_0^\infty n_+(C^{-1/2}AC^{-1/2}-t\id)\,dt
=\Tr(AC^{-1}),
\ee
\end{lemma}
\begin{proof}
    By Sylvester's theorem, $n_+$ is invariant under congruence by invertible matrices, which gives the first equality. The second one can be easily seen by noticing that every eigenvalue $\lambda> 0$ of $C^{-1/2}AC^{-1/2}$ gives a unit contribution in the interval $t\in (0,\lambda)$.
\end{proof} 
\noindent With a similar argument, it is elementary to prove the following identity.
\begin{lemma}\label{lem:2}
    For any Hermitian matrix $X$, we have
\bb\label{eq:E_gamma}
    \int_0^\infty n_+\big(X-s\id\big )\,ds=\Tr X_+.
\ee
In particular, $\int_0^\infty n_+\big(\tfrac At-C-s\id\big )\,ds=\frac 1tE_t(A\|C)$ for all $A,C\geq 0$ and $t>0$.
\end{lemma}
\noindent Now we have all the ingredients to give a simple and direct proof of Frenkel's formula.
\begin{proof}[Proof of Frenkel's formula \eqref{eq:Frenkel}]
Recall that $A\geq 0$ and $B>0$. Consider any arbitrary $C>0$ (or possibly also $C=A\geq 0$), and choose any arbitrary $c\geq  \|C\|_\infty$. Then, we can integrate the following quantity over $s>0$ and $t>0$ in two orders, yielding the same result by Fubini--Tonelli's theorem, as the integrand is manifestly positive:
\bb
\Delta(t,s)\coloneqq n_+\big(\tfrac At-(C+s)\id\big )-n_+\big(\tfrac At-(c+s)\id\big)\geq 0
\ee
Integration in $ds \, dt$ gives, by \eqref{eq:count},
\bb\label{eq:5}
    \int_0^\infty \hspace{-0.8em}ds
    \int_0^\infty \hspace{-0.8em}dt\;
    \Delta(t,s)= \int_0^\infty \hspace{-0.8em}ds\left(
    \Tr[A(C+s\id)^{-1}]-\Tr [A(c+s)^{-1}]\right)=\Tr\big[A(\log c-\log C)\big].
\ee
The last identity follows from a standard integral representation of the operator logarithm. Now, integrating in $dt \, ds$, by Lemma \ref{lem:2} we have
\bb\label{eq:6}
    \int_0^\infty \hspace{-0.8em}dt
    \int_0^\infty \hspace{-0.8em}ds\;
    \Delta(t,s)= \int_0^\infty \frac{dt}t
    \big(E_t(A\|C)-E_t(A\|c\id)\big).
\ee
Comparing \eqref{eq:5} and \eqref{eq:6}, we get the identity
\bb\label{eq:7}
    \Tr[A(\log c-\log C)]=\int_0^\infty \frac{dt}t
    \big(E_t(A\|C)-E_t(A\|c\id)\big).
\ee
Fix $c=\max\{\|A\|_\infty, \|B\|_\infty\}$. Then, evaluate \eqref{eq:7} for $C=B$ and $C=A$, respectively, and take the difference of the corresponding identities, in order to get
\bb
    \Tr[A(\log A-\log B)]&=\int_0^\infty \frac{dt}t
    \big(E_t(A\|B)-E_t(A\|A)\big)\\
    &=\int_0^1 dt
    \big(\Tr[A-B]+E_{1/t}(B\|A)\big)+\int_1^\infty \frac{dt}t
    E_t(A\|B).
\ee
In $(0,1)$ we have used $\Tr X_+=\Tr X+\Tr(-X)_+$, while for $t\geq 1$ we have noticed that $E_t(A\|A)=0$. A change of variable $t\to \frac 1t $ in the first integral completes the proof of~\eqref{eq:Frenkel}.
\end{proof}

\section{Some integral representations for the BS relative entropy}

Let $A\geq 0$ and $B>0$. The Belavkin--Staszewski relative entropy \cite{Belavkin-Staszewski} is defined as
\bb\label{eq:definition}
 D_{BS}(A\|B)\coloneqq\Tr\left[A\log\bigl(A^{1/2}B^{-1}A^{1/2}\bigr)\right].
\ee
The proof of \eqref{eq:Frenkel} for classical probability distributions is a swift application of Taylor's formula for $x\log x$ with integral remainder around $x=1$ \cite{Sason_2016, Hirche_2024}, namely
\bb\label{eq:taylor}
x\log x-x+1
=\int_1^x\frac{x-t}t dt=\int_0^1\frac{(t-x)_+}{t}\,dt
+\int_1^\infty\frac{(x-t)_+}{t}\,dt,\qquad x\geq 0.
\ee
Evaluating this expansion at $\frac{p(x)}{q(x)}$ and summing over $x$ with weights $q(x)$ yields \eqref{eq:Frenkel}. A direct attempt will immediately convince the reader that this approach cannot be extended to the difference of operator logarithms appearing in the definition of the Umegaki relative entropy. However, the expression of the Belavkin--Staszewski relative entropy is better suited to this approach, as we can write \eqref{eq:definition} in the equivalent form $D_{BS}(A\|B)=\Tr[B\, R\log R]$ for $R\coloneqq B^{-1/2}AB^{-1/2}$, and then expand the spectral decomposition of $R\log R$ using \eqref{eq:taylor}. Elementary calculations immediately give the following integral representation.
\begin{prop}\label{prop:BS1} Let $A\geq 0$ and $B>0$. Then, the Belavkin--Staszewski relative entropy can be written as
\bb\label{eq:BS}
D_{BS}(A\|B)
=\Tr[A-B]+\int_1^\infty\frac{dt}t\,E^{BS}_t(A\|B)+\int_1^\infty\frac{dt}{t^2}\,E^{BS}_t(B\|A),
\ee
where $E_t^{BS}(A\|B)\coloneqq \Tr[B(B^{-1/2}AB^{-1/2}-t\id)_+]$\footnote{When the second argument is singular, we extend $E_t^{BS}$ by continuity as $E_t^{BS}(B\|A)\coloneqq\displaystyle\lim_{\epsilon\to 0^+}
E_t^{BS}(B\|A+\epsilon\id)$.}.    
\end{prop}
 Although \eqref{eq:BS} perfectly mimics Frenkel's formula, it does not provide a representation whose integrand pointwise satisfies the data-processing inequality: the quantity $E_t^{BS}$ in \eqref{eq:BS} can indeed increase under a channel.
For instance, take the qutrit states
\bb
A=\left(\begin{smallmatrix}
    1/2 &&\\ & 0 & \\&&1/2
\end{smallmatrix}\right)
\qquad
B=\left(\begin{smallmatrix}
    1/4 &&\\ & 1/4 & \\&&1/2
\end{smallmatrix}\right)
\ee
and apply the measure-and-prepare channel $\Phi:\mathcal{L}(\mathbb{C}^{3})\to \mathcal{L}(\mathbb{C}^{2})$
\bb
\Phi(X)\coloneqq\braket{0|X|0}\ketbra{0}
+\braket{1|X|1}\ketbra{1}
+\braket{2|X|2}\ketbra{+},
\ee
and
\bb
\Phi(A)=\begin{pmatrix}3/4&1/4\\1/4&1/4\end{pmatrix},
\qquad
\Phi(B)=\begin{pmatrix}1/2&1/4\\1/4&1/2\end{pmatrix}.
\ee
A direct computation gives a violation of the data-processing inequality for $1<t<2/\sqrt3$:
\bb
E_t^{BS}(\Phi(A)\|\Phi(B))=\frac12\left(1+\frac1{\sqrt3}-t\right)
>\frac14(2-t)=E_t^{BS}(A\|B).
    \ee
\subsubsection*{An integral representation with pointwise data processing} 
In the same spirit as Proposition \ref{prop:BS1}, it is possible to give another integral representation of the Belavkin--Staszewki relative entropy in terms of a quantity satisfying the data-processing inequality pointwise.
\begin{prop}\label{prop:BS2} Let $A\geq 0$ and $B>0$. Then,
    \bb\label{eq:Hayashi}
D_{BS}(A\|B)
=\Tr[A-B]+\int_0^1(1-\gamma)\Tr\!\left[
(A-B)^2\bigl((1-\gamma)B+\gamma A\bigr)^{-1}
\right]d\gamma.
\ee
Moreover, the integrand satisfies the data-processing inequality under linear, completely-positive, trace-preserving maps.
\end{prop}
The representation in \eqref{eq:Hayashi}, although not explicitly stated in that form, can be traced back to the work of Hayashi \cite{hayashi2005characterizationkindsquantumanalogues}, where it appears as a particular case of a more general class of divergences. The proof we give below is more elementary and direct.

\begin{proof}[Proof of Proposition \ref{prop:BS2}]
After the first equality of \eqref{eq:taylor}, we perform the change of variables $t=1+\gamma(x-1)$, getting
\bb
x\log x-x+1
=(x-1)^2\int_0^1\frac{1-\gamma}{1-\gamma+\gamma x}\,d\gamma,
\qquad x\geq0.
\ee
We then apply the previous identity to the spectral decomposition of $R=B^{-1/2}AB^{-1/2}$, noticing that
\bb
(1-\gamma )B+\gamma A
&=B^{1/2}\bigl((1-\gamma )\id+\gamma B^{-1/2}AB^{-1/2}\bigr)B^{1/2},\\
A-B&=B^{1/2}\bigl(B^{-1/2}AB^{-1/2}-\id\bigr)B^{1/2}.
\ee
Taking the trace against $B$ yields $D_{BS}(A\|B)=\Tr[B\, R\log R]$ in the form of \eqref{eq:Hayashi}.

Now, let $\Phi$ be a completely positive trace-preserving map. Without loss of generality, we restrict its output Hilbert space to the support of $\Phi(B)$, so that $\Phi(B)>0$. For $0<\gamma<1$, the integrand satisfies
\bb\label{eq:pos}
\Phi(A-B)\bigl((1-\gamma )\Phi(B)+\gamma \Phi(A)\bigr)^{-1}\Phi(A-B)\leq
\Phi\!\left((A-B)\bigl((1-\gamma )B+\gamma A\bigr)^{-1}(A-B)\right).
\ee
This is a well known application of the Schur complement to the positive block matrix
\bb\label{eq:Schur}
 ({\rm Id}_2\otimes\Phi)\begin{pmatrix}
(A-B)\bigl((1-\gamma )B+\gamma A\bigr)^{-1}(A-B)&A-B\\
A-B&(1-\gamma )B+\gamma A
\end{pmatrix}\geq0.
\ee
Indeed, the argument of the positive map ${\rm Id}_2\otimes\Phi$ is a positive operator by positivity of its Schur complement. Then, positivity of \eqref{eq:Schur} is equivalent to \eqref{eq:pos}.
This completes the proof of Proposition \ref{prop:BS2}.
\end{proof}

\begin{rem}
    The integrand of \eqref{eq:Hayashi} -- and therefore the Belavkin--Staszewski relative entropy -- satisfies the data-processing inequality under linear, \emph{positive}, trace-preserving maps. Complete positivity is not needed. Indeed, following an argument due to Gurvits and Barnum~\cite{GurvitsBarnum}, who were inspired by \cite{Woronowicz}, the positivity of the left-hand side of \eqref{eq:Schur} directly stems from positivity of $\Phi$ as soon as we prove that the argument of ${\rm Id}_2\otimes\Phi$ in \eqref{eq:Schur} is separable. For simplicity, call $X\coloneqq (1-\gamma )B+\gamma A$ and $Y\coloneqq A-B$, and notice that
    \bb
 \begin{pmatrix}
YX^{-1}Y&Y\\
Y&X
\end{pmatrix}=\id_2 \otimes X^{1/2}\begin{pmatrix}
Z^2&Z\\
Z&\id
\end{pmatrix}\id_2 \otimes X^{1/2} \qquad Z\coloneqq X^{-1/2}YX^{-1/2}.
\ee
In particular, if $Z=\sum_i z_i\ketbra {i}$ is the spectral decomposition of $Z$, we have
\bb
 \begin{pmatrix}
YX^{-1}Y&Y\\
Y&X
\end{pmatrix}
=\sum_i\left(\begin{smallmatrix}
z_i^2&z_i\\
z_i&1
\end{smallmatrix}\right)\otimes X^{1/2}\ketbra{i}X^{1/2},
\ee
which proves separability.
\end{rem}

\noindent For $A,B>0$, the \emph{weighted harmonic mean} is defined as
\bb
A!_\gamma B \coloneqq\bigl((1-\gamma )A^{-1}+\gamma B^{-1}\bigr)^{-1} \qquad \gamma\in [0,1]
\ee
The integral representation of $D_{BS}$ given in Proposition \ref{prop:BS2} can be equivalently rewritten in terms of $A!_\gamma B$.
\begin{prop} Let $A\geq 0$ and $B>0$. Then,
    \bb
D_{\mathrm{BS}}(A\|B)
=\int_0^1\frac{d\gamma}\gamma \Tr[A-A!_\gamma B]\, .
\ee    
\end{prop}

\begin{proof} For brevity, call $X\coloneqq (1-\gamma )B+\gamma A$. Now, the harmonic mean admits the equivalent form $A!_\gamma B=A\bigl((1-\gamma )B+\gamma A\bigr)^{-1}B=AX^{-1}B$, hence the integrand of \eqref{eq:Hayashi} can be written as
\bb
    (1-\gamma)(A-B)X^{-1}(A-B)&=(A-X)X^{-1}\frac{X-B}{\gamma}=\frac{1}\gamma(A+B-X-A!_\gamma B).
\ee
Using the identity above in \eqref{eq:Hayashi}, we get
\bb
\begin{aligned}
D_{\mathrm{BS}}(A\|B)
&=\Tr[A-B]
+\int_0^1
\frac{d\gamma }\gamma \Tr[(1-\gamma )A+\gamma B-A!_\gamma B]=\int_0^1\frac{\Tr[A-A!_\gamma B]}{\gamma }\,d\gamma,
\end{aligned}
\ee
which concludes the proof.
\end{proof}

\subsubsection*{An intermediate divergence and its regularisation} 
Is it possible to simultaneously retain pointwise data processing while expressing the Belavkin-Staszewski relative entropy in terms of an integral of hockey-stick divergences? We conclude our discussion by addressing this question.

According to a seminal result by Matsumoto~\cite{Matsumoto2013}, the Belavkin--Staszewski relative entropy can be identified as the maximal quantum extension of the Kullback--Leibler divergence satisfying the data-processing inequality. As such, for every pair of quantum states $\rho$ and $\sigma$, it can be expressed as a minimisation over \emph{reverse tests} $(\Gamma,p,q)$, i.e.\ triples made of a linear, positive, trace-preserving classical-to-quantum map $\Gamma$ and of two input distributions $p$ and $q$ such that $\Gamma(p)=\rho$ and $\Gamma(q)=\sigma$, namely
\bb\label{eq:Matsumoto}
    D_{BS}(\rho\|\sigma)=\inf_{(\Gamma,p,q)}D(p\|q).
\ee
Similarly, we can consider the maximal quantum extension of the classical hockey-stick divergence, which can be expressed in the equivalent forms~\cite[Eq.~(24)]{RLBT26}
\bb\label{eq:maximal-hockey}
\widehat E_t(\rho\|\sigma)
\coloneqq\inf_{(\Gamma,p,q)}E_t(p\|q)=\min\{\Tr X:0\leq X\leq \rho,\ X\geq \rho-t \sigma\},
\qquad t>0.
\ee
Then, using the integral representation of the classical relative entropy, we can lower bound $D_{BS}$ using the maximal quantum extensions of the hockey-stick divergences:
\bb\label{eq:hat}
    D_{BS}(\rho\|\sigma)=\inf_{(\Gamma,p,q)}&\int_1^\infty\left(\frac 1tE_t(p\|q)+\frac{1}{t^2}E_t(q\|p)\right)dt\\
    \geq &\int_1^\infty\left(\frac 1t\,\widehat E_t(\rho\|\sigma)+\frac{1}{t^2}\widehat E_t(\sigma\|\rho)\right)dt\eqcolon\widehat D(\rho\|\sigma),
\ee
where in the second line we have moved the infimum to the two terms inside the integral. 
The divergence $\widehat D(\rho\|\sigma)$ is a particular instance of the \emph{maximal hockey-stick $f$-divergences} of \cite[Example IV.38]{hiai2026hockeystickfdivergences} for $f(x)=x\log x$. In particular, it satisfies the data-processing inequality, as it is defined as the integral of a quantity satisfying the data-processing inequality pointwise. 

Can the inequality in \eqref{eq:hat} be turned into an equality for arbitrary pairs of states? In the next statement, we show that this is not the case, unless we regularise it.
\begin{prop}\label{prop:BS3} The divergence
\bb
    \widehat D(\rho\|\sigma)=\int_1^\infty\left(\frac 1t\,\widehat E_t(\rho\|\sigma)+\frac{1}{t^2}\widehat E_t(\sigma\|\rho)\right)dt
\ee
satisfies the inequalities
\bb\label{eq:bound}
    D(\rho\|\sigma)\leq \widehat D(\rho\|\sigma) \leq D_{BS}(\rho\|\sigma)
\ee
for all pairs of states $\rho$ and $\sigma$. Moreover, there exists a pair of states such that both the inequalities are simultaneously strict. In addition, for all pairs of states $\rho$ and $\sigma$, we have
    \bb\label{eq:reg}
        D_{BS}(\rho\|\sigma)=\lim_{n\to\infty}\frac 1n\widehat D(\rho^{\otimes n}\|\sigma^{\otimes n})=\lim_{n\to\infty}\frac 1n \int_1^\infty \frac{dt}{t}\widehat E_t(\rho^{\otimes n}\|\sigma^{\otimes n}).
    \ee
\end{prop}

\begin{proof}
The lower bound in \eqref{eq:bound} immediately follows from the inequality $\widehat E_t\geq E_t$ together with Frenkel's formula \eqref{eq:Frenkel}. Although in \eqref{eq:hat} we already motivated the upper bound, it is convenient to give a proof that is analogous to the lower bound. In particular, by Proposition \ref{prop:BS1}, it is sufficient to prove that $\widehat E_t\leq E^{BS}_t$ for all $t>0$. The operator \bb
X_{BS}^t\coloneqq \sigma^{1/2}(\sigma^{-1/2}\rho\sigma^{-1/2}-t\id)_+\sigma^{1/2}
\ee
satisfies
    $0\leq X_{BS}^t\leq \rho$ and $X_{BS}^t\geq \rho-t\sigma$,
hence, it can be used to upper bound the optimisation in \eqref{eq:maximal-hockey}:
\bb
    \widehat E_t(\rho\|\sigma)\le\Tr X_{BS}^t=E_t^{BS}(\rho\|\sigma),
\ee
and of course this inequality also holds with the states interchanged. The arguments given above to prove the bounds in \eqref{eq:bound} provide a key tool to give a direct construction of states that make the inequalities simultaneously strict. Indeed, by a continuity argument of the hockey-stick divergences in the parameter $t$, it is sufficient to find a pair of states $\bar \rho$ and $\bar \sigma$ such that
\bb
     E_1(\bar \rho\|\bar \sigma)<\widehat E_1(\bar \rho\|\bar \sigma)<E_1^{BS}(\bar \rho\|\bar \sigma).
\ee
For instance, consider the qubit states
\bb
\rho=\frac16\begin{pmatrix}5&2\\2&1\end{pmatrix},
\qquad
\sigma=\frac16\begin{pmatrix}1&2\\2&5\end{pmatrix}, \qquad \rho-\sigma=\frac 23 \begin{pmatrix}1&\\&-1\end{pmatrix}.
\ee
Clearly, $E_1(\rho\|\sigma)=\Tr[\rho-\sigma]_+=2/3$. Now, we use the semi-definite program in \eqref{eq:maximal-hockey} to bound $\widehat E_1$.
Any $X\ge0$ with $X\ge \rho-\sigma$ satisfies $\Tr X\ge X_{11}\ge2/3$. By contradiction, suppose that this lower bound can be attained in \eqref{eq:maximal-hockey}. Then, we must set $X_{22}=0$; therefore, to ensure the positivity of $X$, we need $X_{12}=X_{21}=0$, which would yield the unique minimiser $X=(\rho-\sigma)_+$. However, such $X$ violates the constraint $X\leq \rho$, since
\bb
 \rho-(\rho-\sigma)_+=\frac16\begin{pmatrix}1&2\\2&1\end{pmatrix}
\ee
has a negative eigenvalue $-1/6$.
Thus, $E_1(\rho\|\sigma)<\widehat E_1(\rho\|\sigma)$. For the other inequality, recall that $X_{BS}^1$ is a feasible point for \eqref{eq:maximal-hockey}. Therefore, since $\rho-X^1_{BS}>0$ by direct computation, for $\epsilon$ small enough also 
\bb
X=(1-\varepsilon)X_{BS}^1+\varepsilon (\rho-\sigma)_+
\ee
is feasible, thus
$\widehat E_1(\rho\|\sigma)\leq \Tr X<E_1^{BS}(\rho\|\sigma)$.

We now move to the final claim of Proposition \ref{prop:BS3}. The case $\supp(\rho)\nsubseteq \supp (\sigma)$ is simple, so we give the proof of Eq.\ \eqref{eq:reg} under the assumption $\supp(\rho)\subseteq \supp (\sigma)$.
Combining
\cite[Prop.~1 and Eq.\ (24)]{RLBT26} with
\cite[Prop.~2, Eq.~(32)]{RLBT26}, we get
\bb\label{eq:inverse-aep}
\lim_{n\to\infty}\frac1n\log\inf\left\{t>0:
\widehat E_t(\rho^{\otimes n}\|\sigma^{\otimes n})
\leq\varepsilon\right\}
=D_{BS}(\rho\|\sigma) \qquad \forall \epsilon\in (0,1).
\ee
By arbitrariness of $\epsilon$ in the previous equation, and by decreasing monotonicity of $\widehat E_t$ in $t>0$, the bound $0\leq \widehat E_t(\rho^{\otimes n}\|\sigma^{\otimes n})\leq 1$ yields
\bb\label{eq:threshold}
\lim_{n\to\infty}\widehat E_{e^{nr}}(\rho^{\otimes n}\|\sigma^{\otimes n})
=
\begin{cases}
1&\text{for}\quad 0<r<D_{BS}(\rho\|\sigma),\\
0&\text{for}\quad r>D_{BS}(\rho\|\sigma).
\end{cases}
\ee
Indeed, below the threshold $r=D_{BS}(\rho\|\sigma)$, the divergence $\widehat E_{e^{nr}}(\rho^{\otimes n}\|\sigma^{\otimes n})$ will eventually exceed every fixed
$\varepsilon<1$, while above the threshold it will eventually be smaller than every $\varepsilon>0$.

By the very definition of the Belavkin--Staszewski relative entropy, we can bound
$D_{BS}(\rho\|\sigma)\leq \log\|\sigma^{-1/2}\rho\sigma^{-1/2}\|\eqcolon r_{\max}<\infty$.
Performing the change of variables $t\to e^{nr}$ and applying Lebesgue's theorem in the following integral, we have
\bb
\begin{aligned}
\lim_{n\to\infty}\frac1n\int_1^\infty\frac{dt}{t}
\widehat E_t(\rho^{\otimes n}\|\sigma^{\otimes n})
&=\lim_{n\to\infty}\int_0^{r_{\max}}\hspace{-0.8em}dr\,
\widehat E_{e^{nr}}(\rho^{\otimes n}\|\sigma^{\otimes n})= D_{BS}(\rho\|\sigma).
\end{aligned}
\ee
In addition, using again the simple bound $0\leq \widehat E_t(\sigma^{\otimes n}\|\rho^{\otimes n})\leq 1$, we compute
\bb\label{eq:reverse-vanishes}
0\leq\lim_{n\to\infty}\frac1n\int_1^\infty
\widehat E_t(\sigma^{\otimes n}\|\rho^{\otimes n})\,\frac{dt}{t^2}
\leq \lim_{n\to\infty}\frac1n\int_1^\infty\frac{dt}{t^2}
=0.
\ee
This completes the proof of \eqref{eq:reg}.
\end{proof}

\subsection*{Acknowledgements} 
The story behind this paper deserves a few words. At the beginning of my PhD, my supervisor, Ludovico Lami, who was teaching a course on complex analysis at the time, introduced me to Frenkel's integral formula and, as my very first research problem, asked me to find a simple and elegant proof of this result, convinced that there was no inherent need to resort to complex analysis. Three years and numerous attempts later, I must admit that his intuition was right. I am deeply grateful to Ludovico for teaching me to look for the proof \emph{from the Book} behind every result. I would also like to thank Péter Frenkel for insightful conversations, whom I had the pleasure of meeting in person at the workshop \emph{Quantum Information Theory and Mathematical Physics 2026} in Budapest, organised by Milán Mosonyi, to whom I am grateful for the invitation.
\smallskip

\noindent The author acknowledges financial support from the European Union (ERC StG ETQO, Grant Agreement no.\ 101165230).

\subsection*{AI disclosure} GPT-6.2 Astra was used to assist in the development of the proofs and the revision of the manuscript.

\subsection*{Note added}
In concurrent and independent work, Yoeli and Gour \cite{yoeli2026halfpageprooffrenkelsintegral} obtained an elementary proof of Frenkel’s formula using an approach analogous to that presented in Section \ref{sec:elementary}.
\bibliography{biblio}

\end{document}